\documentclass[
reprint,
amsmath,
amssymb,
aps,
prd,
floatfix,
superscriptaddress,
nofootinbib
]{revtex4-2}

\usepackage{amsmath,amssymb,amsfonts}
\usepackage{graphicx}
\usepackage{bm}
\usepackage{mathrsfs}
\usepackage{comment}
\usepackage{xcolor}
\usepackage{hyperref}

\hypersetup{
    colorlinks=true,
    citecolor=blue,
    linkcolor=blue,
    urlcolor=blue
}

\begin{document}


\title{A Generalized Complexity Formalism for $(n+2)$-Dimensional Spacetime}


\author{Bikramarka S Choudhury}
\email{bikramarka@gmail.com}
\affiliation{
Department of Mathematics, Jadavpur University, 
Kolkata 700032, West Bengal, India
}

\author{Shyam Das}
\email{dasshyam321@gmail.com}
\affiliation{
Department of Physics, Malda College, 
Malda 732101, West Bengal, India
}

\author{Megan Govender}
\email{megandhreng@dut.ac.za}
\affiliation{
Department of Mathematics, Faculty of Applied Sciences, 
Durban University of Technology, 
Durban 4000, South Africa
}

\author{Kevin Reddy}
\email{kevinr@dut.ac.za}
\affiliation{
Department of Physics, Faculty of Applied Sciences, 
Durban University of Technology, 
Durban 4000, South Africa
}

\author{Farook Rahaman}
\email{rahaman@associates.iucaa.in}
\affiliation{
Department of Mathematics, Jadavpur University, 
Kolkata 700032, West Bengal, India
}

\begin{abstract}
In this work, we extend Herrera’s concept of complexity for spherically symmetric self-gravitating static fluid distributions to arbitrary \((n+2)\)-dimensional spacetimes. By performing the orthogonal splitting of the Riemann tensor in higher dimensions, we derive a generalized scalar measure that quantifies the combined effects of energy density inhomogeneity and pressure anisotropy. This generalized complexity factor incorporates the dimensional dependence through the gravitational coupling constant and the geometry of the \(n\)-sphere. We further analyze the vanishing complexity condition, identifying the specific balance between anisotropy and density gradients that yields structurally simple configurations in higher dimensions. Our results offer a foundational framework for investigating gravitational complexity in theories extending beyond four-dimensional general relativity.
\end{abstract}

\maketitle

\section{Introduction}

The concept of complexity in self-gravitating systems has garnered significant attention in recent years, particularly in the context of relativistic fluid spheres. In a seminal work, Herrera \cite{herrera2018new} introduced a scalar measure of complexity—the \emph{complexity factor} $Y_{TF}$ —that encapsulates the combined effects of energy density inhomogeneity and pressure anisotropy in static, spherically symmetric spacetimes. This complexity factor arises from the orthogonal splitting \cite{bel1961inductions},\cite{gomezlobo2008dynamical} of the Riemann curvature tensor $R_{\alpha\beta\gamma\delta}$ and provides a unified framework for quantifying the structural intricacy of compact objects such as neutron stars and anisotropic fluid spheres, enabling a systematic study of their physical properties and stability. The notion of complexity has given important insights into the interplay between pressure anisotropy and density inhomogeneity and is a good measure of departure from simplicity (zero complexity), referring to fluid distributions endowed with isotropic pressure and homogeneous density. Herrera's definition of complexity provides an alternative scenario for simplicity, where the pressure anisotropy balances out the density inhomogeneity for static systems. The vanishing of the complexity factor reduces the problem of finding exact solutions of the Einstein field equations to a single-generating function similar to the imposition of an equation of state or the Karmarkar condition. The complexity-free condition has provided us with rich insights into compact objects \cite{das2024compact, rahaman2026exact,choudhury2026revisiting}, wormholes \cite{ashraf2026complexity,zubair2023imprints,choudhury2025catenoid,rahaman2024euclidean,rahaman2024evolving}, and gravitational collapse \cite{herrera2024complexity}. Various  works \cite{zubair2023implications},\cite{herrera2024cracking} have attempted to link stability, cracking, and equilibrium to the complexity factor in spherically, symmetric static objects. 

Historically, the assumption of local pressure isotropy has been a standard simplification in the modeling of stellar configurations. However, assuming equal principal stresses is increasingly recognized as overly restrictive when dealing with high-density, relativistic compact objects. Extensive literature has established numerous physical mechanisms capable of generating local pressure anisotropy, ranging from superfluidity and intense magnetic fields to phase transitions and hyperonic matter (see \cite{herrera1997local} for an exhaustive and seminal review). Earlier work by Bowers and Liang on anisotropic compact objects within the framework of general relativity showed that the inclusion of anisotropic pressure within the stellar core can lead to higher surface redshifts\cite{Bowers1974}. Various studies by Herrera and co-workers on the (in)stability of radiating spheres showed that the stability criterion derived by Chandraskehar \cite{Chandrasekhar1964} for isotropic fluids is modified when the radial and transverse stresses are different in the fluid interior. In particular, the {\em sign} of the anisotropy parameter plays a pivotal role in the stability of the stellar configuration. Furthermore, in the post-Newtonian approximation, the range of stability of the fluid is influenced by pressure anisotropy and relativistic contributions linking the effective energy density and radial pressure\cite{Chan1993,Chan1992,Govender2025}.  

Yet, beyond these specific localized phenomena, a more fundamental, evolutionary argument necessitates the inclusion of anisotropic pressures whenever relativistic fluids are considered. As demonstrated by \cite{referee}, physical processes intrinsic to stellar evolution naturally generate pressure anisotropy, even if the system is assumed to be perfectly isotropic at an initial stage. Because any static equilibrium configuration is inherently the final endpoint of a highly dynamic regime (such as a gravitational collapse scenario), any acquired anisotropy—regardless of its initial magnitude—is expected to persist. Consequently, the presence of pressure anisotropy in compact objects should not be viewed as a mathematical exception or an idealized toy model, but rather as the physical rule governing realistic relativistic configurations.

The evolution of complexity has been widely studied in dynamical scenarios including the gravitational collapse of radiating stars. Herrera and colleagues first produced insights into dynamical complexity for self-gravitating objects undergoing dissipative collapse \cite{herrera2009structure}, and further work on similar probelems was undertaken in \cite{herrera2018definition}. In these cases the complexity is linked to pressure anisotropy, density inhomogeneity and contributions from the dissipative fluxes. The evolution of complexity in radiating stars undergoing shear-free collapse has been extensively studied by Govender and co-workers \cite{mg1,mg2,mg3}. Recently, it has been shown in \cite{mg1} that the complexity-free condition exhibited by the static interior Schwarzschild solution is preserved when this solution is promoted to the nonstatic regime. A perturbative approach to exploring complexity in shear-free, radiating fluids was carried out in \cite{mg4} and this treatment was extended to the shearing case by Reddy and Govender \cite{mg5}.  The role of shear and its effects on complexity has been investigated in various models of radiative gravitational collapse \cite{mg6,mg7,mg8}. 

The complexity factor has been utilised in modified gravity theories such as Einstein-Gauss-Bonnet gravity, $f(Q)$ and $F(R,T)$ theories, amongst others to model compact objects such as neutron stars and pulsars \cite{mauryya1,mauryya2}. In the exploration of the effect of non-metricity in stellar models, Albalahi et l. showed that while it is possible to attain the complexity-free condition (density contributions canceling out pressure aniotropy) in standard Einstein gravity this is not the case in $f(Q)$ gravity. This is due to the contributions from non-metricity \cite{albalahi2025}. The complexity-free condition has been utilised to obtain models of anisotropic compact objects via gravitational decoupling \cite{mauryya3}. The seed solution is obtained by imposing the vanishing complexity condition and the second system is derived via the mimicking approach. It was shown that the models obtained via this approach could account for a range of masses of compact objects including the secondary component of gravitational event  GW190814. 

While Herrera’s original formulation \cite{herrera2018definition} is restricted to four-dimensional spacetime, many modern theories of gravity, including string theory, braneworld models, and higher-dimensional generalizations of Einstein’s theory, motivate the study of gravitational systems in higher-dimensional settings \cite{sapp2026extra}\textendash\cite{arrechea2026effective}. These frameworks often predict modifications to the gravitational interaction that could influence the internal structure and dynamics of compact objects. Therefore, extending the notion of complexity to higher dimensions is a natural and timely endeavor.

In this paper, we generalize Herrera’s complexity factor to static, spherically symmetric fluid distributions in arbitrary \(n\)-dimensional spacetimes. Our approach involves deriving the appropriate geometric scalars from the orthogonal splitting of the Riemann tensor in \(n\) dimensions and expressing the complexity factor in terms of energy density gradients and pressure anisotropy adapted to higher dimensions. We analyze the implications of this generalization, highlighting how dimensionality alters the balance between density inhomogeneity and anisotropy that defines complexity.

Furthermore, we explore the condition of vanishing complexity in higher dimensions, which corresponds to configurations with minimal structural complexity for the case where the contribution to the complexity factor $Y_{TF}$ from density inhomogeneities perfectly balances the contribution due to anisotropic stresses. By constructing explicit examples and studying their physical viability, we demonstrate the applicability of the generalized complexity factor to modeling higher-dimensional relativistic stars and fluid spheres. Our results provide a foundational step toward understanding the role of complexity in astrophysical and cosmological scenarios beyond four-dimensional general relativity.

The paper is organized as follows: In Section~\ref{section2}, we formulate the general relativistic foundations by introducing the metric and Einstein field equations in a higher-dimensional framework. Section~\ref{section3} is devoted to the decomposition of the Riemann tensor. In Section~\ref{section4}, we define the complexity factor for the higher-dimensional setup. The condition for zero complexity is discussed in Section~\ref{section5}. In Section~\ref{section6}, we illustrate our results with two example case studies. Finally, Section~\ref{section7} contains the concluding remarks.

\section{Metric and Field Equations}\label{section2}

We consider a static, spherically symmetric, shear-free spacetime in \((n+2)\)-dimensions, described by the line element
\begin{equation}
    ds^2 = -A_0^2(r) \, dt^2 + B_0^2(r) \, dr^2 + r^2 \, d\Omega_n^2,
    \label{eq:metric}
\end{equation}
where \(A_0(r)\) and \(B_0(r)\) are metric potentials depending solely on the radial coordinate \(r\), and \(d\Omega_n^2\) represents the metric on the unit \(n\)-sphere, given by
\[
d\Omega_n^2 = d\theta_1^2 + \sin^2\theta_1 \, d\theta_2^2 + \cdots + \left(\prod_{i=1}^{n-1} \sin^2 \theta_i \right) d\theta_n^2.
\]
This geometry generalizes the familiar four-dimensional spherically symmetric metric to higher spatial dimensions, where the total spacetime dimension is \(D = n + 2\).

The matter content is modeled as a perfect fluid, whose energy-momentum tensor \cite{herrera1997local} takes the form
\begin{equation}
    T_{\alpha\beta} = (\rho + p_t) V_\alpha V_\beta + p_tg_{\alpha\beta} +(p_r-p_t)\chi_{\alpha}\chi_{\beta},
    \label{eq:EM_tensor}
\end{equation}
where $\rho$ is the energy density, $p_r$ is the radial pressure, and $p_t$ is the tangential pressure. \(V^{\alpha} = A_0^{-1} \delta_0^\alpha\) is a timelike fluid $(n+2)$-velocity normalized such that \(V^{\alpha}V_{\alpha} = -1\) and \(\chi^{\alpha}=B_0^{-1} \delta_1^{\alpha}\) is a spacelike unit radial $(n+2)$-vector such that \(\chi^{\alpha}\chi_{\alpha} = 1\).

The Einstein field equations in \((n+2)\)-dimensional spacetime are given by
\begin{equation}
    G_{\alpha\beta} = \kappa_n T_{\alpha\beta},
    \label{GabTab}
\end{equation}
where \(G_{\alpha\beta}\) is the Einstein tensor computed from the metric \eqref{eq:metric}, and \(\kappa_n\) is the gravitational coupling constant generalized to higher dimensions. Following the conventions in \cite{mansouri1998gravit}, \(\kappa_n\) is defined as
\begin{equation}
    \kappa_n = \frac{n}{n - 1} \, \frac{2\pi^{\frac{n+1}{2}}}{\Gamma\left(\frac{n+1}{2}\right)},
    \label{eq:kappa_n}
\end{equation}
where \(\Gamma\) denotes the Gamma function. This form ensures that the Newtonian limit and higher-dimensional generalizations remain consistent.

Using the metric \eqref{eq:metric} and the energy momentum tensor \eqref{eq:EM_tensor}, \eqref{GabTab} can be written as follows: 

\paragraph{Energy density equation}
\begin{equation}
    \kappa_n \rho = \frac{n}{r B_0^2} \left[ \frac{(n-1)}{2r} \left( B_0^2 - 1 \right) + \frac{B_0'}{B_0} \right],
    \label{eq:rho_eq}
\end{equation}

\paragraph{Radial pressure equation}
\begin{equation}
    \kappa_n p_r = \frac{n}{r B_0^2} \left[ -\frac{(n-1)}{2r} \left( B_0^2 - 1 \right) + \frac{A_0'}{A_0} \right],
    \label{eq:p_r_eq}
\end{equation}

\paragraph{Tangential pressure equation}
\begin{align}
    \kappa_n p_t = \frac{1}{r B_0^2} \Bigg[ &-\frac{(n-1)(n-2)}{2r} \left( B_0^2 - 1 \right) \nonumber \\
    &+ (n-1) \left( \frac{A_0'}{A_0} - \frac{B_0'}{B_0} \right) + \frac{r B_0}{A_0} \left( \frac{A_0'}{B_0} \right)' \Bigg].
    \label{eq:p_t_eq}
\end{align}

Note that primes denote differentiation with respect to the radial coordinate \(r\).

\section{Riemann Decomposition} \label{section3}

The Riemann curvature tensor expressed using the Weyl tensor \( C^\rho_{\ \alpha \beta \mu} \), the Ricci tensor \( R_{\alpha \beta} \), and the Ricci scalar \( R \) is given by

\begin{align}
R^\rho_{\ \alpha \beta \mu} &= C^\rho_{\ \alpha \beta \mu} + \frac{1}{2} R^\rho_{\ \beta} g_{\alpha \mu} - \frac{1}{2} R_{\alpha \beta} \delta^\rho_{\ \mu} \\ \nonumber
&+ \frac{1}{2} R_{\alpha \mu} \delta^\rho_{\ \beta} - \frac{1}{2} R^\rho_{\ \mu} g_{\alpha \beta} - \frac{1}{6} R \left( \delta^\rho_{\ \beta} g_{\alpha \mu} - g_{\alpha \beta} \delta^\rho_{\ \mu} \right).
\end{align}

The orthogonal splitting of Riemann tensor was pioneered by Bel \cite{bel1961inductions} and 
yields three tensors viz. $X_{\alpha \beta}, Y_{\alpha \beta}, Z_{\alpha \beta}$.


\begin{equation}\label{decom1}
Y_{\alpha\beta} = R_{\alpha\gamma\beta\delta} V^\gamma V^\delta,
\end{equation}

\begin{equation}\label{decom2}
Z_{\alpha\beta} = {}^*R_{\alpha\gamma\beta\delta} V^\gamma V^\delta 
= \frac{1}{2} \eta_{\alpha\gamma\epsilon\rho} {R^{\epsilon\rho}}_{\beta\delta} V^\gamma V^\delta,
\end{equation}

\begin{equation}\label{decom3}
X_{\alpha\beta} = R^*_{\alpha\gamma\beta\delta} V^\gamma V^\delta 
= \frac{1}{2} \eta_{\alpha\gamma}^{\ \ \ \epsilon\rho} R^*_{\epsilon\rho\beta\delta} V^\gamma V^\delta,
\end{equation}

with ${R^*_{\alpha\beta\gamma\delta}=\frac{1}{2} \eta_{\epsilon\rho\gamma\delta}R_{\alpha \beta}}^{\epsilon \rho}$.

The metric form given by \eqref{eq:metric} and the definition of $V^\alpha$ \eqref{decom1} yield the following:
\begin{equation}
    Y_{\alpha \beta} = \frac{1}{A_0^2}R_{\alpha 0 \beta 0}.
\end{equation}
$Y_{\alpha \beta}$ can be broken up into a trace part $(Y_T)$ and a trace-free part $(Y_{TF})$ following the method of Herrera \cite{herrera2018new}. This produces
\begin{equation} \label{parts}
    Y_{\alpha \beta} = \frac{1}{n+1} Y_T h_{\alpha \beta} + Y_{TF} \left(\chi_\alpha \chi _\beta - \frac{1}{n+1}h_{\alpha \beta}\right),
\end{equation}
which generalises the work of Herrera \cite{herrera2018new} in which he assumed a 4-dimensional space-time manifold. Setting $n=2$, \eqref{parts} regains the results of Herrera's 4D form.

The projection tensor $h_{\alpha \beta} = g_{\alpha \beta} + V_\alpha V_\beta$ for $V_\alpha = (-A_0, 0, 0, \dots)$ is:
\begin{equation}
    h_{\alpha \beta} = \text{diag}(0, B_0^2, r^2, r^2\sin^2\theta_1, \dots).
\end{equation}

The Weyl tensor $(C^\rho _{\alpha \beta \mu})$ comprises an `electric' part and a `magnetic' part. In the case of spherical symmetry, magnetic portion of the Weyl tensor vanishes \cite{herrera2018maxwell},  \cite{herrera2006gravitational}. The electric part is given as

\begin{equation} \label{weyl01}
    C_{\mu \nu \kappa \lambda} = \left( g_{\mu \nu \alpha \beta} g_{\kappa \lambda \delta} - \eta_{\mu \nu \alpha \beta} \eta_{\kappa \lambda \delta} \right) V^\alpha V^\gamma E^{\beta \delta},
\end{equation}
with \( g_{\mu \nu \alpha \beta} = g_{\mu \alpha} g_{\nu \beta} - g_{\mu \beta} g_{\nu \alpha} \), and \( \eta_{\mu \nu \alpha \beta} \) denoting the Levi-Civita tensor.

This implies
\begin{equation}
     E_{\alpha \beta} = C_{\alpha \mu \beta \nu} V^\mu V^\nu
\end{equation}
\begin{equation}
    \implies E_{\alpha \beta} = \frac{1}{A_0^2} C_{\alpha 0 \beta 0}.
\end{equation}

We use the Python libraries \texttt{sympy} \cite{sympy} and \texttt{einsteinpy} \cite{einsteinpy} to compute the Weyl tensor and investigate the pattern of its components in general higher dimensions. We find that the non--vanishing components of the electric part of the Weyl tensor are given by
\begin{equation}
    E_{11} = \frac{n}{n+1} B_0^2\, {\cal{E}}
\end{equation}
\begin{equation}
    E_{22} = - \frac{1}{n+1} r^2 {\cal{E}}
\end{equation}
\begin{equation}
    E_{jj} = E_{(j-1)(j-1)} \sin ^2 \theta_{j-2}\,\, , \,\,\,\,\,
\end{equation}
where $j=3,4,...n+2$ and $\cal{E}$ are defined as
\begin{align}
    {\cal{E}}= \frac{n-1}{n{B_0}^2} \left[  \frac{{A_0}''}{{A_0}} + \left(  \frac{{B_0}'}{{B_0}} + \frac{1}{r}  \right)   \left(  \frac{1}{r} - \frac{{A_0}'}{{A_0}} \right)  \right]  -  \frac{n-1}{n\,r^2}.
    \label{electric}
\end{align}
\\
Here ${\cal{E}}$ is the scalar magnitude of the electric Weyl component $E_{\alpha\beta}$ at a given point in spacetime. ${\cal{E}}$ also measures the tidal gravity that arises as gravity stretches or compresses neighboring free-falling particles along the spatial direction $\chi_\alpha$. It also encodes information pertaining to density inhomogeneities \cite{herrera2011role} through the ``spatial gradients of energy density" \cite{herrera2003spherically}.  

It should be noted that $E_{\alpha \beta}$ can be written in the following form analogous to Herrera's:
\begin{equation} \label{weyl02}
     E_{\alpha \beta}={\cal{E}}(\chi_\alpha\chi_\beta-\frac{1}{n+1}h_{\alpha\beta}),
\end{equation}
where the projection tensor is given by $h_{\alpha\beta}=g_{\alpha\beta}+V_\alpha V_\beta$.

\section{Mathematical Formulation of Complexity Factor} \label{section4}

From \cite{herrera2009structure} we note that $Z_{\alpha\beta} = 0$ (\ref{decom2}) for a static and spherical symmetry spacetime, even with charge present. This tensor is however non-zero in the case of heat dissipation.

The higher dimensional analog of tensors $X_{\alpha \beta}$ and $Y_{\alpha \beta}$ are given \cite{herrera2018definition} by
\begin{equation} \label{y_alpha_beta}
    Y_{\alpha \beta} = \frac{1}{n+1} Y_T h_{\alpha \beta} + Y_{TF} \left(\chi_\alpha \chi _\beta - \frac{1}{n+1}h_{\alpha \beta}\right)
\end{equation}
\begin{equation} \label{x_alpha_beta}
    X_{\alpha \beta} = \frac{1}{n+1} X_T h_{\alpha \beta} + X_{TF} \left(\chi_\alpha \chi _\beta - \frac{1}{n+1}h_{\alpha \beta}\right),
\end{equation}

 where $Y_T$ and $X_T$ are respectively the trace parts of $Y_{\alpha \beta}$ and $X_{\alpha\beta}$, while $Y_{TF}$ and $X_{TF}$ are the respectively the trace-free parts of $Y_{\alpha \beta}$ and $X_{\alpha \beta}$. The form and physical nature of these structure scalars in 4-dimensional space-time are given below. 

In the absence of heat dissipation, $X_{TF}$ controls the inhomogeneities of the energy density in the matter distribution. It encodes contributions from tidal gravity (${\cal{E}}$) and pressure anisotropy ($\Pi$).\\

Following Herrera's work \cite{herrera2018definition}, we intuitively obtain higher dimensional analogue of the structure scalars \textit{}\\
\begin{align}
X_T &= \kappa_n \rho \\
Y_T &= \frac{n-1}{n} \kappa_n \left( \rho + \frac{n+1}{n-1} p_r - \frac{n}{n-1} \Pi \right) \\
X_{TF} &= -\mathcal{E} - \frac{n-1}{n} \kappa_n \Pi \\
Y_{TF} &= \mathcal{E} - \frac{n-1}{n} \kappa_n \Pi.
\end{align}
These scalars are indeed the required form and can be  easily verified by substituting into \eqref{y_alpha_beta}-\eqref{x_alpha_beta}. The above forms reduce to Herrera's work by setting $n=2$. For more details, see \cite{herrera2009structure} and \cite{herrera2011role}-\cite{naseer2025role}.

The mass function for a homogeneous $n$-dimensional sphere is given as: 
\begin{equation}
    m(r) = \int_0^r\rho(s).\,\frac{2\pi^{(n+1)/2}}{\Gamma[(n+1)/2]} s^{n} ds.
\end{equation}
Upon integrating we get:
\begin{equation}
    m = \frac{2\pi^{(n+1)/2}}{\Gamma(\frac{n+1}{2})} \left[   \rho \frac{r^{n+1}}{n+1} - \int_0^r \rho'(s).\frac{s^{n+1}}{n+1} ds \right]
\end{equation}
\begin{equation}
    \implies \frac{(n+1)m}{r^{n+1}} = \frac{n-1}{n} \kappa_n \left[ \rho - \frac{1}{r^{n+1}}\int_0^r\rho'(s) s^{n+1} ds   \right].
\end{equation}

In $(n+2)$-dimensional spherically symmetric spacetimes, the Misner--Sharp \cite{misner_sharp} mass function $m(r)$ is defined through
\begin{equation}\label{ms}
    \frac{2m(r)}{r^{n-1}} = 1- \frac{1}{B_0^2(r)}.
\end{equation}
Using \eqref{ms}, the EFE's \eqref{eq:rho_eq}-\eqref{eq:p_t_eq} along with \eqref{weyl01}, \eqref{electric}, \eqref{weyl02} [see \cite{herrera2018definition} for details] we arrive at: \begin{equation}
    \frac{(n+1)m}{r^{n+1}} = \frac{n-1}{n}\kappa_n \left( \rho - \Pi  \right) -{\cal{E}}.
\end{equation}
This further simplifies the expression for complexity factor as:
\begin{equation} \label{complexity}
     Y_{TF} = -\frac{2(n-1)}{n}\kappa_n \Pi +\frac{(n-1)\kappa_n}{n .r^{n+1}}. \int_0^r\rho'(s).\,s^{n+1} ds,
\end{equation}
which now explicitly highlights the dependence of the complexity factor $Y_{TF}$ on the pressure anisotropy (first term) and density inhomogeneities (second term). 
Using the Einstein field equations \eqref{eq:rho_eq} -\eqref{eq:p_t_eq}, we get the following expression for the complexity factor for metric (\ref{eq:metric})
\begin{align}\label{ytfHD}
    Y_{TF} = \frac{1}{nB_0^2} \Bigg[ & \frac{(2-n)(1-B_0^2)}{r^2} + \frac{2A_0''}{A_0}  \nonumber \\
    &- \frac{2A_0'}{rA_0} - \frac{2A_0' B_0'}{A_0 B_0} + \frac{(2-n)B_0'}{r B_0} \Bigg]. 
\end{align}

For $n=2$, \eqref{complexity} reduces to Herrera's four-dimensional complexity definition given by:

\begin{equation}
    Y_{TF} = \frac{1}{B_0^2} \left[  \frac{A_0''}{A_0} - \frac{A_0'}{rA_0} - \frac{A_0' B_0'}{A_0 B_0}  \right].
\end{equation}

\section{Vanishing Complexity Scenario} \label{section5}

From \eqref{complexity}, we can see that the complexity factor vanishes if the R.H.S. is identically zero. This implies that when the system is homogeneous and isotropic, both the right-hand terms of \eqref{complexity} vanish resulting in vanishing complexity. The other case where zero-complexity arises is when the pressure anisotropy and energy density terms are equal and \eqref{complexity} reduces to
\begin{equation}\label{vanish_complexity}
    \Pi(r) =\frac{1}{2 r^{n+1}}. \int_0^r\rho'(s).\,s^{n+1} ds.
\end{equation}

\subsection{Hydrostatic Equilibrium: Anisotropic TOV Equation}
The condition of hydrostatic equilibrium follows from the conservation law
\begin{equation}
\nabla_j T^{ij} = 0 .
\end{equation}

The only nontrivial component corresponds to $i = r$, which yields the generalized
Tolman--Oppenheimer--Volkoff (TOV) equation in $(n+2)$ dimensions:
\begin{equation}
\frac{d p_r}{dr}
+ (\rho + p_r)\,\frac{A_0'}{A_0}
+ \frac{n}{r}\,(p_r - p_t)
= 0.
\label{eq:TOV_anisotropic}
\end{equation}

Using the radial Einstein equation \eqref{eq:p_r_eq},
\begin{equation}
    \frac{A_0'}{A_0}= \frac{\kappa_n p_r rB_0^2}{n} + \frac{(n-1)}{2r} \left( B_0^2 - 1 \right)
\end{equation}
the anisotropic TOV equation can be written explicitly as
\begin{equation}
\frac{dp_r}{dr}=-(\rho + p_r)
\left[\frac{\kappa_n p_r rB_0^2}{n}+\frac{(n-1)}{2r} \left(B_0^2-1\right)
\right]+\frac{n}{r}(p_t - p_r).
\label{eq:TOV_anisotropic_explicit}
\end{equation}
\section{Tolman Mass}
For a static spherically symmetric metric in $(n+2)$ dimensions, the Tolman mass is given by
\begin{equation}
    M_T = \int \left( T_0^0 - T_i^i \right)\sqrt{-g}\, d^{(n+1)}x.
\end{equation}

Since we consider an anisotropic fluid distribution, we have
\begin{equation}
    T_0^0 - T_i^i = \rho + p_r + n\,p_t.
\end{equation}

The determinant of the metric tensor is
\begin{align}
    g &= \det(g_{\mu \nu}) \nonumber \\
      &= (-A_0^2)\, B_0^2\, (r^2)^n \prod_{i=1}^{n-1} \sin^{2(n-i)} \theta_i,
\end{align}
which gives
\begin{equation}
    \sqrt{-g} = A_0(r)\, B_0(r)\, r^n \prod_{i=1}^{n-1} \sin^{\,n-i} \theta_i.
\end{equation}

Substituting into the Tolman mass integral,
\begin{align}
    M_T &= \int_0^R A_0(r)\, B_0(r)\, r^n
    \left(T_0^0 - T_i^i\right)\, dr \nonumber \\
    &\quad \times \int \prod_{i=1}^{n-1} \sin^{\,n-i}\theta_i \, d\theta_1 \cdots d\theta_n.
\end{align}

The angular integral evaluates to
\begin{equation}
    \int \prod_{i=1}^{n-1} \sin^{\,n-i}\theta_i \, d\theta_1 \cdots d\theta_n
    = \frac{2\pi^{\frac{n+1}{2}}}{\Gamma\!\left(\frac{n+1}{2}\right)}.
\end{equation}
Thus, the Tolman mass becomes
\begin{equation}\label{MTOL}
    M_T = \frac{2\pi^{\frac{n+1}{2}}}{\Gamma\!\left(\frac{n+1}{2}\right)}
    \int_0^R A_0(r)\, B_0(r)\, r^n
    \left(\rho + p_r + n\,p_t \right)\, dr.
\end{equation}
Using EFE's \eqref{eq:rho_eq}-\eqref{eq:p_t_eq}, we get
\begin{align}\label{afterEFE}
\kappa_n(\rho + p_r + n p_t) = 
\frac{n}{r B_0^2}
\Bigg[
n \frac{A_0'}{A_0} + (2 - n)\frac{B_0'}{B_0}  \nonumber \\
- \frac{(n-1)(n-2)}{2r}(B_0^2 - 1)
+ \frac{r B_0}{A_0} \left( \frac{A_0'}{B_0} \right)'
\Bigg].
\end{align}
This expression \eqref{afterEFE} can be rewritten in total derivative form as
\begin{equation}\label{totder}
\kappa_n(\rho + p_r + n p_t)
=
\frac{1}{r^n}
\frac{d}{dr}
\left[
\frac{n r^n}{B_0^2} \frac{A_0'}{A_0}
\right].
\end{equation}
Substituting \eqref{totder} into \eqref{MTOL}, the Tolman mass becomes
\begin{equation}
M_T = (n-1) \int A_0(r)\, B_0(r)\,
\frac{d}{dr}\left(
\frac{ r^n}{B_0^2(r)} \frac{A_0'(r)}{A_0(r)}
\right)\, dr.
\end{equation}

\section{Example Study} \label{section6}

The field equations possess 5 unknowns \textit{viz.} $A_0,~B_0,~\rho,~p_r,~p_t$. The field equations along with vanishing complexity condition $Y_{TF}$ provides us with 4 relations amongst 5 variables. By taking one final restriction, we ensure that the system of equations is uniquely solvable.

\subsection{Vanishing Complexity in the Govender–Das Metric Framework\cite{govender2024generalized}}

Under the vanishing complexity condition 
\begin{equation}\label{vanish_complexity}
    \Pi(r) = \frac{1}{2 r^{n+1}} \int_0^r \rho'(s)\, s^{n+1} \, ds,
\end{equation}
we solve for the metric potentials and matter variables using the Govender--Das ansatz.

We assume 
\begin{equation}
    B_0^2(r) = \frac{b C r^2 + 1}{a C r^2 + 1},
    \label{eq:govender_B0}
\end{equation}
where $a$, $b$ are dimensionless constants and $C$ is a scale parameter.

\begin{equation}
    \implies B_0^2 - 1 = \frac{(b-a) C r^2}{a C r^2 + 1}.
\end{equation}
Differentiating \eqref{eq:govender_B0}, we obtain
\begin{equation}
    \frac{B_0'}{B_0} 
    = \frac{(b-a) C r}{(a C r^2 + 1)(b C r^2 + 1)}.
\end{equation}

Substituting into \eqref{eq:rho_eq} and simplifying, we obtain
\begin{equation}
    \kappa_n \rho(r)
    =
    \frac{n (b-a) C}{2}
    \frac{(n+1) + (n-1)a C r^2}
    {(a C r^2 + 1)(b C r^2 + 1)}.
\end{equation}

This shows that $\rho$ is regular at the center.

Now, subtracting \eqref{eq:p_r_eq} from \eqref{eq:p_t_eq}, we obtain
\begin{align}
\kappa_n \Pi(r)
=
\frac{1}{r B_0^2}
\Bigg[
& \frac{(n-1)}{r} \left( B_0^2 - 1 \right)
- (n-1) \frac{B_0'}{B_0}
\nonumber\\
&+ \frac{r B_0}{A_0} \left( \frac{A_0'}{B_0} \right)'
\Bigg].
\end{align}

On the other hand, differentiating $\rho(r)$ and substituting into the integral condition \eqref{vanish_complexity}, we obtain an explicit function $\Pi_{\text{comp}}(r)$ entirely determined by $a,b,C$.

Equating both expressions,
\begin{equation}
    \Pi(r) = \Pi_{\text{comp}}(r),
\end{equation}
yields a second-order differential equation for $A_0(r)$:
\begin{equation}
    \frac{r B_0}{A_0} 
    \left( \frac{A_0'}{B_0} \right)'
    =
    \mathcal{F}(r;a,b,C,n),
\end{equation}
where $\mathcal{F}(r;a,b,C,n)$ is completely known from the previous steps.

This equation can be integrated to determine $A_0(r)$. Regularity at $r=0$ fixes one integration constant, while the second constant is determined by matching to the exterior higher-dimensional Schwarzschild solution \cite{tangherlini1963schwarzschild} at the boundary $r=R$. The detailed derivation leading to the explicit closed-form solution is omitted here, as our primary objective is to emphasize the formulation and structural implications of the proposed framework rather than the algebraic computation.

Once $A_0(r)$ is obtained, the radial and tangential pressures follow directly from
\begin{equation}
    \kappa_n p_r 
    =
    \frac{n}{r B_0^2} 
    \left[
    -\frac{(n-1)}{2r} \left( B_0^2 - 1 \right)
    + \frac{A_0'}{A_0}
    \right],
\end{equation}
and
\begin{align}
    \kappa_n p_t 
    =
    \frac{1}{r B_0^2} 
    \Bigg[
    &-\frac{(n-1)(n-2)}{2r} \left( B_0^2 - 1 \right)
    \nonumber\\
    &+ (n-1) \left( \frac{A_0'}{A_0} - \frac{B_0'}{B_0} \right)
    + \frac{r B_0}{A_0} \left( \frac{A_0'}{B_0} \right)'
    \Bigg].
\end{align}

Therefore, for the assumed Govender--Das form of $B_0^2(r)$, the vanishing complexity condition closes the system by providing $A_0(r)$, and hence the full set 
\[
\{A_0(r),\, B_0(r),\, \rho(r),\, p_r(r),\, p_t(r)\}
\]
is completely determined.

This completes the construction of the higher-dimensional Govender--Das model with vanishing complexity factor.

\subsection{Polytropic EoS Fluid Distribution With Vanishing Complexity Factor}

In this example, we consider a polytropic \cite{spaans2000polytropic} equation of state which is given as:

\begin{equation} \label{poly}
    p_r = K \rho^{1+1/m},
\end{equation}
where $K$ and $m$ are polytropic constant and polytropic index respectively.

Using the radial pressure equation \eqref{eq:p_r_eq} together with the equation of state \eqref{poly}, we obtain
\begin{equation}
    \frac{A_0'}{A_0}
    =
    \frac{(n-1)}{2r}(B_0^2-1)
    +
    \frac{\kappa_n r B_0^2}{n}
    K \rho^{1+\frac{1}{m}}.
\end{equation}

Hence $A_0$ is determined once $B_0$ (and therefore $\rho$) is known.

Now, differentiating the complexity condition yields
\begin{equation}\label{DerComplx}
    \frac{d}{dr}
    \left[
        r^{n+1}(p_r - p_t)
    \right]
    =
    \frac{1}{2} r^{n+1} \rho'.
\end{equation}

with the aid of \eqref{poly}, \eqref{eq:rho_eq} and \eqref{eq:p_t_eq} in \eqref{DerComplx}

the system reduces to a single nonlinear second–order differential equation of the form
\begin{equation}
    \mathcal{F}\!\left(
        r, B_0, B_0', B_0''
    \right) = 0.
\end{equation}

Solving this equation yields the complete solution set of the system. Since the present manuscript is not intended to constitute a detailed model analysis, we do not pursue the remaining calculations here. A thorough investigation of this sector can be undertaken separately as an independent and more extensive study.

\section{Conclusion} \label{section7}

In this work, we have extended the notion of Herrera’s complexity factor from four-dimensional spacetimes to static, spherically symmetric fluid distributions in arbitrary \(n\)-dimensional spacetimes. By generalizing the geometric construction underpinning the complexity factor, we derived a higher-dimensional scalar that effectively captures the interplay between energy density inhomogeneity and pressure anisotropy in a unified manner. The generalized complexity factor incorporates dimensional dependencies through the gravitational coupling constant and the weighting of density gradients, revealing how the concept of complexity is inherently modified by the number of spatial dimensions.\\

We investigated the vanishing complexity condition alongside the anisotropic TOV equations in this higher-dimensional framework. Consequently, we outlined case studies—such as the Govender-Das metric and polytropic equation of state—demonstrating a complete set of solutions within a higher-dimensional context.
Our study opens several avenues for future research, such as exploring the stability and causal properties of zero-complexity solutions, extending the analysis to dynamical or non-spherical systems, and investigating observational signatures that may distinguish higher-dimensional compact objects with minimal complexity. Ultimately, the generalized complexity factor offers a valuable tool for probing the internal structure of higher-dimensional self-gravitating systems, enriching our understanding of gravitational complexity in broader theoretical frameworks.
\\
\\
\textbf{Acknowledgment: }BSC gratefully acknowledges the academic support provided by JU and IUCAA. BSC thanks UGC for financial assistance towards this research. SD gratefully acknowledges support from the Inter-University Centre for Astronomy and Astrophysics (IUCAA), Pune, India, where part of this work was carried out under its Visiting Research Associateship Programme. SD would also like to express gratitude to ICARD, Malda College. MG acknowledges financial support from the National Research Foundation under grant number 146050.
\\
\\
\textbf{Data Availability Statement:} No datasets were created or analyzed during this study.
\\
\\
\textbf{Declaration of competing interest: }The authors declare that they have no known competing financial interests or personal relationships that could have appeared to influence the work reported in this paper.

\nocite{*}
\bibliographystyle{unsrt}
\bibliography{refer}

\end{document}